\documentclass{article}

\usepackage{arxiv}              

\usepackage[utf8]{inputenc}
\usepackage[T1]{fontenc}
\usepackage{mathptmx}           
\usepackage{amsmath,amssymb,amsthm}
\usepackage{graphicx}
\usepackage{booktabs}
\usepackage{microtype}
\usepackage[authoryear]{natbib}
\usepackage{url}
\usepackage[colorlinks=true,allcolors=blue]{hyperref}

\newtheorem{theorem}{Theorem}
\DeclareMathOperator{\erf}{erf}

\hypersetup{
  pdftitle={On the existence of a normal approximation to the distribution of the ratio of two independent normal random variables},
  pdfauthor={Eloísa Díaz-Francés, Francisco J. Rubio},
  pdfkeywords={Coefficient of variation, ratio of normal means, ROC curve}
}

\title{On the existence of a normal approximation to the distribution of the
ratio of two independent normal random variables}

\renewcommand{\shorttitle}{Normal approximation to the ratio of two normal variables}
\renewcommand{\headeright}{Accepted manuscript}
\renewcommand{\undertitle}{Accepted manuscript}

\author{Elo\'{\i}sa D\'{\i}az-Franc\'{e}s \\
  Centro de Investigaci\'{o}n en Matem\'{a}ticas (CIMAT)\\
  A.P. 402, Guanajuato 36000, M\'{e}xico\\
  \texttt{diazfran@cimat.mx}
  \And
  Francisco J. Rubio \\
  Department of Statistics\\
  University of Warwick\\
  Coventry, CV4 7AL
}

\date{December 2011\thanks{This is the accepted manuscript of an article
published in \emph{Statistical Papers} 54(2): 309--323 (2013). The final
publication is available at Springer via
\url{https://doi.org/10.1007/s00362-012-0429-2}.}}

\begin{document}

\maketitle

\begin{abstract}
The distribution of the ratio of two independent normal random
variables $X$ and $Y$ is heavy tailed and has no moments. The shape
of its density can be unimodal, bimodal, symmetric, asymmetric,
and/or even similar to a normal distribution close to its mode. To
our knowledge, conditions for a reasonable normal approximation to
the distribution of $Z=X/Y$ have been presented in scientific
literature only through simulations and empirical results. A proof
of the existence of a proposed normal approximation to the
distribution of $Z,$ in an interval $I$ centered at $\beta =E\left(
X\right) /E\left( Y\right) ,$ is given here for the case where both
$X$ and $Y$ are independent, have positive means, and their
coefficients of variation fulfill some conditions. In addition, a
graphical informative way of assessing the closeness of the
distribution of a particular ratio $X/Y$ to the proposed normal
approximation is suggested by means of a Receiver Operating
Characteristic (ROC) curve.
\end{abstract}



\section{Introduction}
\label{sec:intro}

The distribution of the ratio of independent normal variables $X$ and $Y$
with positive means arises naturally in many scientific areas such as
cytometry \citep{LD98,S05,W92}, physiology \citep{K00}, risk analysis \citep{H75}, DNA microarrays \citep{B02}, and others. The random
variable $Z=X/Y$ has no finite moments and its distribution $F_{Z}$ is heavy
tailed \citep{H69,M06}. Both the density and distribution of $Z$ have
complicated expressions that are given in Section~\ref{sec:dist}. The shape of $F_{Z}$
can be bimodal, asymmetric, symmetric, and even close to a normal
distribution, depending largely on the values of the coefficient of
variation of $Y.$

In many applications, the parameter of interest is the ratio of means $\beta
=E\left( X\right) /E\left( Y\right) $ in its own right. Due to the
complicated expressions of the density and distribution of $Z,$ it has been
of interest to approximate $F_{Z}$ with a normal distribution with location
parameter $\beta $ in order to simplify making inferences about $\beta $ (\citealp{W92}; \citealp{P99}; see \citealp{DS01}, for a discussion about
this practice in flow cytometry). In addition the issue of having paired
normal observations can complicate the separate estimation about $\beta $
due to the large number of additional parameters to be eliminated (see \citealp{S87}; \citealp{CS87}). However, the conditions on the parameters of
$F_{Z}$ in order to determine whether a normal distribution can approximate $F_{Z}$ reasonably well, have only been given empirically after performing
simulations or exploratory studies in scientific literature \citep{M06,H75}.
Since $F_{Z}$ is heavy tailed, it is not possible to approximate it
reasonably well on the whole real line with a normal distribution. However,
we will show in Section~\ref{sec:exist} that given a normal variable $X$ satisfying some
conditions on the parameters, there exists a normal distribution that
approximates well $F_{Z}$, corresponding to a certain $Y$ and $Z=X/Y$ ,
within an interval centered at $\beta $.

Sections~\ref{sec:examples} and~\ref{sec:application} provide examples and an application to exhibit practical
ways of using this result. The goal is to check whether for a given pair of
normal variables $X$ and $Y$ the proposed normal approximation to their
ratio is reasonable or not. One way of doing this is to compare visually the
plots of the density functions of $Z$ and the corresponding normal
approximation. The plot of the corresponding ROC curve is quite useful as
well for comparing the distributions of Z and of the normal approximation.

\section{The Distribution of \texorpdfstring{$Z$}{Z}}
\label{sec:dist}

Consider the case of two independent normal variables $X$ and $Y$ with
strictly positive means and variances $(\mu _{x},\sigma _{x}^{2})$ and $(\mu
_{y},\sigma _{y}^{2}),$ respectively. The case where their coefficients of
variation, $\delta _{x}=\sigma _{x}/\mu _{x}$, $\delta _{y}=\sigma _{y}/\mu
_{y}$, are smaller than one will be considered here. The joint distribution
of $X$ and $Y$ depends only on four parameters $\left( \mu _{x},\sigma
_{x},\mu _{y},\sigma _{y}\right) $ in this case since the correlation
between $X$ and $Y$ is zero.

Therefore, the joint density of $Y$ and $Z=X/Y$ can be obtained from that of
$X$ and $Y,$ by the change of variable theorem, and it will depend as well
on the same four parameters. Consider the following one to one convenient
reparametrization,
\begin{equation*}
\left( \mu _{x},\sigma _{x},\mu _{y},\sigma _{y}\right) \longleftrightarrow
\left( \beta ,\rho ,\delta _{y},\sigma _{x}\right) ,
\end{equation*}
where $\beta =\mu _{x}/\mu _{y}$, $\rho =\sigma _{y}/\sigma _{x}.$
The joint density of $Y$ and $Z$ can be factored as
\begin{equation*}
f_{Y,Z}\left( y,z;\beta ,\rho ,\delta _{y},\sigma _{x}\right) =f_{Z}\left(
z;\beta ,\rho ,\delta _{y}\right) \ f_{Y\mid Z}\left( y\mid z;\beta ,\rho
,\delta _{y},\sigma _{x}\right) ,
\end{equation*}
where $f_{Z}\left( z;\beta ,\rho ,\delta _{y}\right) $ is the
marginal density function of $Z$. This density $f_{Z}$ depends only on the
three identifiable parameters $\left( \beta ,\rho ,\delta _{y}\right) $ and
can be expressed as
\begin{equation}
f_{Z}\left( z;\beta ,\rho ,\delta _{y}\right) =\frac{\rho }{\pi (1+\rho
^{2}z^{2})}\exp \left[ -\frac{\left( \rho ^{2}\beta ^{2}+1\right) }{2\delta
_{y}^{2}}\right] \left\{ 1+\sqrt{\frac{\pi }{2}}q\erf \left( \frac{q}{\sqrt{2}}\right) \exp \left( \frac{q^{2}}{2}\right) \right\} ,
\end{equation}
where
\begin{equation*}
q=\frac{\left( 1+\beta \rho ^{2}z\right) }{\delta _{y}\sqrt{1+\rho ^{2}z^{2}}}.
\end{equation*}

\cite{M06} presented an expression with a similar structure but for the
density of $Z^{\ast }=\rho Z.$

\cite{K00} also gave an equivalent expression that has been used in
physiological applications. It is given here in terms of the
quantity $q$ for simplicity,
\begin{align}
\label{densiz}
f_{Z}\left( z;\beta ,\rho ,\delta _{y}\right) &=\frac{\rho }{\pi (1+\rho
^{2}z^{2})}\left\{ \exp \left[ -\frac{\left( \rho ^{2}\beta ^{2}+1\right) }{2\delta _{y}^{2}}\right] \right.  \notag \\
&\quad \left. +\sqrt{\frac{\pi }{2}}q\erf \left(
\frac{q}{\sqrt{2}}\right) \exp \left[ -\frac{\rho ^{2}\left( z-\beta
\right) ^{2}}{2\delta _{y}^{2}\left( 1+\rho ^{2}z^{2}\right)
}\right] \right\} .
\end{align}

The distribution function of $Z$, $F_{Z}$ can be obtained as in \cite{H69},
from the bivariate normal cumulative distribution function, or by numerical
integration of this density.

The coefficient of variation $\delta _{y}$ plays the role of a shape
parameter of $f_{Z}$. This parameter also determines the probability that $Y$
takes negative values since
\begin{equation}
\label{pmenorcero}
F_{Z}\left( 0\right) =P\left[ Y\leq 0\right] =\Phi \left( -\frac{1}{\delta
_{y}}\right) ,
\end{equation}
where $\Phi $ is the standard normal distribution. In order for
this probability to be negligible, say smaller than a given small positive
value $h>0,$ an upper bound must be imposed on $\delta _{y}$ such as
\begin{equation}
\label{epsideltay}
\delta _{y}\leq -\Phi ^{-1}\left( h\right) ^{-1}.
\end{equation}

Therefore, depending on what is considered to be a negligible probability,
the value of $h$ can be selected and through \eqref{epsideltay} an upper bound for $\delta _{y}$ is determined. The reverse holds as well,
every time an upper bound is assigned to $\delta _{y},$ a corresponding
value of $h$ is implicitly being set. As examples, if $\delta _{y}\leq 0.43,$
this bound corresponds to $h=0.01$ and $\delta _{y}\leq 0.32$ to $h=0.001.$

The cases where $F_{Z}$ can be close to a normal distribution have been
established empirically or through simulations in several works \citep{M28,M65,K00}. \cite{K00} mentioned that normal approximations to $Z$
are good whenever $\delta _{y}\leq 0.1$ (this corresponds to a probability
of observing negative values of $Y$ smaller or equal to $h=7.6\times
10^{-24}).$ \cite{M06} provides as a practical rule that if $a<2.256$ and $b>4$, then $Z$ is approximately normally distributed, where $a=\delta
_{x}^{-1}$ and $b=\delta _{y}^{-1};$ Marsaglia's rule is equivalent to
requiring that $\delta _{x}>0.443$ and $\delta _{y}<0.25$ (with
corresponding $h=3.2\times 10^{-5}).$ Marsaglia actually considers a
slightly different ratio $Z^{\ast }$ of normal variables, but the
relationship with the ratio considered here is that $Z^{\ast }=\rho Z$,
since we are assuming here that $X$ and $Y$ are not correlated. \cite{H75}
give the rule of thumb that if $\delta _{x}\geq 0.19$, and $\delta _{y}\leq
0.09$ $($with associated $h=5.5\times 10^{-29})$, then that $F_{Z}$ is close
to a normal distribution. \cite{G30} stated that if $\delta _{y}\leq 1/3,$ $\left( h=0.0013\right) ,$ then the normal approximation to the distribution
of $Z^{\ast }$ (and consequently of $Z)$ is reasonable. Though these results
establish different bounds for the coefficients of variation, all of them
coincide in requiring that $\delta _{y}$ should be sufficiently small.

The fact that the coefficient of variation $\delta _{y}$ determines the
probability of observing negative values of $Y$, as stated in \eqref{pmenorcero}, has an important effect on the distribution of $Z.$
Note that
\begin{equation}
\label{resul1}
\lim_{\delta _{y}\rightarrow 0}P\left[ Y\leq 0\right] =\lim_{\delta
_{y}\rightarrow 0}\Phi \left( -\frac{1}{\delta _{y}}\right) =0.
\end{equation}

The following result presented by \cite{H69} helps to understand why the
magnitude of $\delta _{y}$ plays such an important role in determining the
shape of the distribution $F_{Z}.$ Hinkley defined the following function of
$z$,
\begin{align}
\label{HinkleyAprox}
F^{\ast }\left( z\right) &=\Phi \left( \frac{z\mu _{y}-\mu _{x}}{\sqrt{\sigma _{x}^{2}+z^{2}\sigma _{y}^{2}}}\right) =\Phi \left( \frac{z-\beta }{\delta _{y}\sqrt{\rho ^{-2}+z^{2}}}\right) = \Phi \left( \frac{z-\beta }{\sqrt{\delta _{x}^{2}\beta ^{2}+z^{2}\delta _{y}^{2}}}\right) ,
\end{align}
and noted that $F_{Z}\left( z\right) $ could be expressed as the
sum of $F^{\ast }\left( z\right) $ plus other terms that involved the
probability of $Y$ being negative and that were negligible when $\delta _{y}$
was sufficiently small. Thus he obtained an upper bound for the absolute
difference of $F_{Z}$ and $F^{\ast }$ in terms of the coefficient of
variation of $Y$,
\begin{equation*}
\left\vert F_{Z}\left( z;\beta ,\rho ,\delta _{y}\right) -F^{\ast }\left(
z\right) \right\vert \leq \Phi \left( -\frac{1}{\delta _{y}}\right) .
\end{equation*}

Finally he proved that $\ F^{\ast }\left( z\right) $ converges uniformly to $F_{Z}\left( z\right) $ whenever the coefficient of variation $\delta _{y}$
tends to zero. However note that $F^{\ast }\left( z\right) $ is not normal.
Moreover it is not even a distribution since $F^{\ast }\left( -\infty
\right) \neq 0$ and $F^{\ast }\left( \infty \right) \neq 1$ if $\delta
_{y}>0 $. The normal approximation to $F_{Z}$ presented in the following
section overcomes these deficiencies. Nevertheless, Hinkley's result is
crucial for the proof of the existence of a normal approximation to $F_{Z}$
that will be stated as the theorem of Section~\ref{sec:exist}.

\section{The Proposed Normal Approximation to \texorpdfstring{$F_{Z}$}{F\_Z}}
\label{sec:approx}

Both reparametrizations $\left( \beta ,\delta _{x},\delta _{y}\right) $ and $\left( \beta ,\rho ,\delta _{y}\right) $ will be used for $F_{Z},$
indistinctly from here on, for convenience. The first parametrization
involves both coefficients of variation explicitly, and as mentioned, these
parameters have been used in literature to determine when a normal
approximation to $F_{Z}$ might be reasonable. However, the second
parametrization permits to give algebraic expressions in a simpler way.

The normal approximation that is being proposed here was obtained after
considering the Taylor series expansion of the function $h\left( X,Y\right)
=X/Y=Z$ of the ratio of two independent normal random variables $X$ and $Y$
with positive means about the point $\left( \mu _{x},\mu _{y}\right) $.
Considering only up to the first order term of the expansion and taking
expectation on both sides of this approximation, the expected value of $Z$,
if it were finite, could be approximated with
\begin{equation}
\label{muz}
\beta =\frac{\mu _{x}}{\mu _{y}}.
\end{equation}

In a similar way, a second order approximation to the variance of $Z$, if it
were finite, could be
\begin{equation}
\label{sigz}
\sigma _{z}^{2}=\beta ^{2}\left( \delta _{x}^{2}+\delta _{y}^{2}\right)
=\delta _{y}^{2}\left( \rho ^{-2}+\beta ^{2}\right) .
\end{equation}

So a natural proposal for a normal approximation to $F_{Z}$ is the following
normal distribution function with mean $\beta $, variance $\sigma _{z}^{2}$,
and distribution
\begin{equation}
\label{noraprox}
G\left( z;\beta ,\rho ,\delta _{y}\right) =\Phi \left( \frac{z-\beta }{\beta
\sqrt{\delta _{x}^{2}+\delta _{y}^{2}}}\right) =\Phi \left( \frac{z-\beta }{\delta _{y}\sqrt{\rho ^{-2}+\beta ^{2}}}\right) .
\end{equation}

The distribution $G$ is proper in contrast to Hinkley's $F^{\ast }\left(
w\right) $. However, note the similarity of the arguments of $\Phi $ in both
expressions, the difference being only in the denominator; $G$ considers $\beta ^{2}$ and $F^{\ast }$ involves $z^{2}.$

\section{Existence of a Normal Approximation to \texorpdfstring{$F_{Z}$}{F\_Z}}
\label{sec:exist}

\begin{theorem}\label{thm:approx}
Let $X$ be a normal random variable with positive
mean $\mu _{x},$ variance $\sigma _{x}^{2}$ and coefficient of variation $\delta _{x}=\left. \sigma _{x}\right/ \mu _{x}$ such that $0<\delta
_{x}<\lambda \leq 1$, where $\lambda $ is a known constant. For every $\varepsilon >0,$ there exists $\gamma (\varepsilon )\in \left( 0,\sqrt{\lambda ^{2}-\delta _{x}^{2}}\right) $ and also a normal random
variable $Y$ independent of $X,$ with positive mean $\mu _{y},$ variance $\sigma _{y}^{2}$ and coefficient of variation $\delta _{y}=\left. \sigma
_{y}\right/ \mu _{y}$ that satisfy the conditions,
\begin{equation}
\label{desigdelta}
0<\delta _{y}\leq \gamma (\varepsilon )\leq \sqrt{\lambda ^{2}-\delta
_{x}^{2}}<\lambda ,
\end{equation}
for which the following result holds.

Any $z$ that belongs to the interval
\begin{equation}
\label{intervalo}
I=\left[ \beta -\frac{\sigma _{z}}{\lambda },\beta +\frac{\sigma _{z}}{\lambda }\right] ,
\end{equation}
where $\beta =\mu _{x}/\mu _{y},$ and $\sigma _{z}=\beta \sqrt{\delta
_{x}^{2}+\delta _{y}^{2}}=\delta _{y}\sqrt{\rho ^{-2}+\beta ^{2}},$ satisfies that
\begin{equation}
\label{desigdist}
\left\vert G\left( z\right) -F_{Z}\left( z\right) \right\vert <\varepsilon ,
\end{equation}
where $G\left( z\right) $ is the distribution function of a normal
random variable with mean $\beta ,$ variance $\sigma _{z}^{2},$ as given in \eqref{noraprox}, and $F_{Z}$ is the distribution function of $Z=X/Y$. \end{theorem}

Note that the restriction $\delta _{y}<\sqrt{\lambda ^{2}-\delta _{x}^{2}},$
which is equivalent to $\lambda ^{-1}\sqrt{\delta _{y}^{2}+\delta _{x}^{2}}$
$<1 $, guarantees that the left endpoint of the interval $I$ and all points
within it are always positive. That is, the normal approximation holds only
for positive values of $z$.

\begin{figure}[ht]
\centering
\includegraphics[width=6cm]{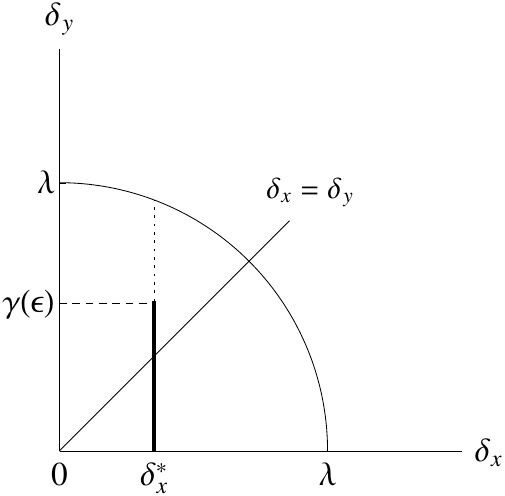}
\caption{The thick vertical black line indicates pairs of values $(\delta_{x},\delta_{y})$ for which the normal approximation is close to $F_{Z}$ within the interval $I$, for a given $\delta^{*}_{x}$.}
\label{fig:region}
\end{figure}

Figure~\ref{fig:region} exhibits on the parameter space of the coefficients of variation $\left( \delta _{x},\delta _{y}\right) $ the segment of the line where the $\delta _{y}$ of the random variable $Y$ in Theorem~\ref{thm:approx} could
be, for a given $\delta _{x}^{\ast }$. Note that once a given $Y$ fulfills
the closeness between the corresponding $G$ to $F_{Z}$, any other $Y^{\ast }$
with smaller coefficient of variation will satisfy this result too. The
proof of Theorem~\ref{thm:approx} is given in the Appendix.

\section{Some Examples}
\label{sec:examples}

A very useful graphical way of comparing any pair of distributions $F$ and $G $ is provided by the Relative Operating Characteristic (ROC) curve, which
as presented in \cite{K03} consists of the points $\left[ G\left( z\right)
,F\left( z\right) \right] $ for $z\in \mathbb{R}$. Equivalently, the ROC
curve is the plot of the function $ROC\left( t\right) =F\left[ G^{-1}\left(
t\right) \right] $ for $t\in \left[ 0,1\right] .$ The ROC curve lies within
the unit square, $\left[ 0,1\right] \times \left[ 0,1\right] $. Closeness to
the 45 degree line, $F\left( z\right) =G\left( z\right) $, indicates that
the distributions being compared are close to each other, and viceversa,
departures from this line indicate differences between the distributions. A
pair of lines at a given distance from the equality line were marked in the
plots as a reference.

The additional plots of the densities and distributions of the normal
approximation and of the given $Z$ are very informative too. These plots can
show for a given pair of variables $X$, $Y$, and values $\left( \varepsilon
,\lambda \right) ,$ according to Theorem~\ref{thm:approx}, whether the
proposed normal approximation is close or not to the actual distribution of $Z$. Note that the length of the interval $I$ where the approximation stated
in Theorem~\ref{thm:approx} holds depends inversely on the size of $\lambda $.

Five examples are given here where the involved parameters are set to
certain fixed values with the purpose of illustrating several interesting
cases that can arise. Different values of $\delta _{x}$ and $\delta _{y}$
were selected for the same values of $\lambda =0.5,$ $\varepsilon =0.03$,
and $\beta =2.$ For each case, it will be checked whether the proposed
normal approximation, corresponding to those fixed values of the parameters,
is close or not to $F_{Z}.$

\begin{figure}[ht]
\centering
\begin{tabular}{cc}
\includegraphics[width=0.46\textwidth]{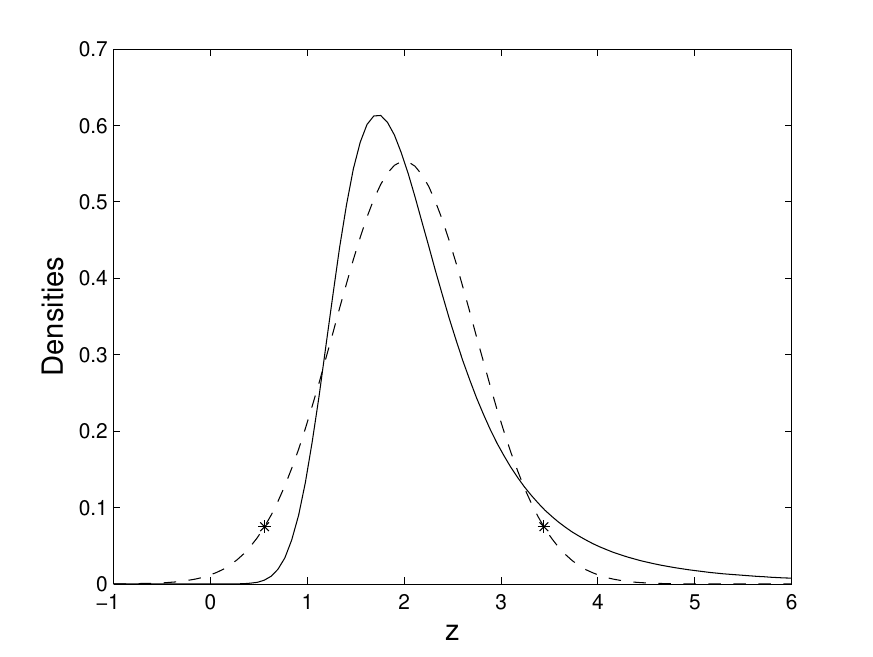} &
\includegraphics[width=0.46\textwidth]{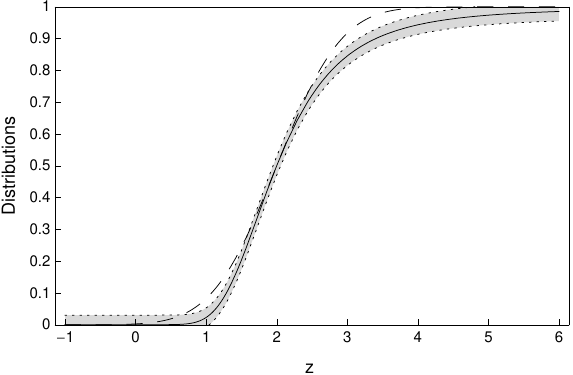} \\
(a) & (b) \\[1ex]
\multicolumn{2}{c}{\includegraphics[width=0.46\textwidth]{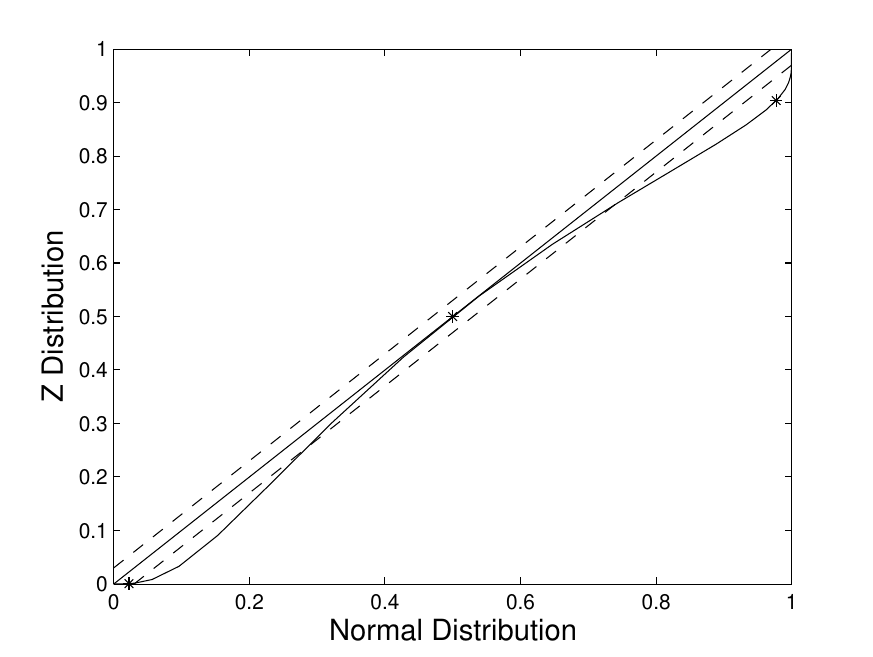}} \\
\multicolumn{2}{c}{(c)}
\end{tabular}
\caption{Example 1. A case of a bad normal approximation (dashes) to $F_{Z}$ (solid line); (a) Density functions; (b) Distribution functions, $\pm 0.03$ band in dots; (c) ROC curve (solid), $\pm 0.03$ band in dashes.}
\label{fig:ex1}
\end{figure}

\begin{figure}[ht]
\centering
\begin{tabular}{cc}
\includegraphics[width=0.46\textwidth]{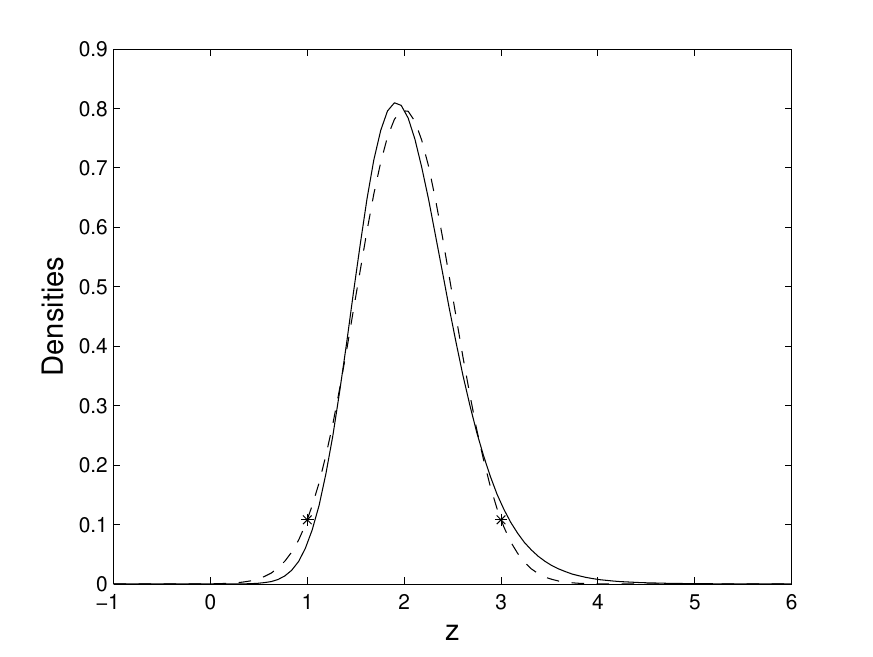} &
\includegraphics[width=0.46\textwidth]{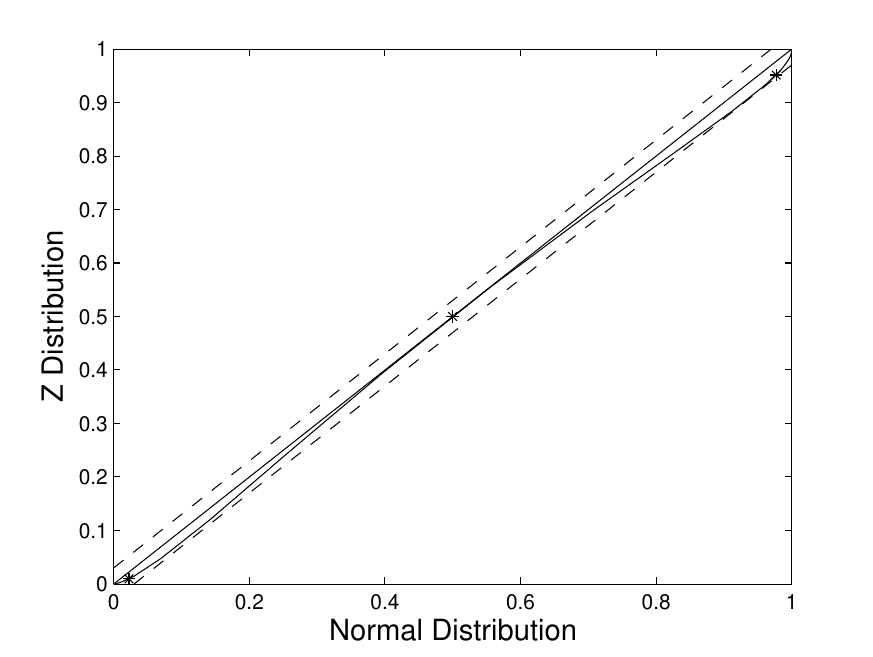} \\
(a) & (b)
\end{tabular}
\caption{Example 2. A case where the normal approximation (dashes) to $F_{Z}$ (solid line) is reasonable; (a) Density functions; (b) ROC curve (solid), $\pm 0.03$ band in dashes.}
\label{fig:ex2}
\end{figure}

\begin{figure}[ht]
\centering
\begin{tabular}{cc}
\includegraphics[width=0.46\textwidth]{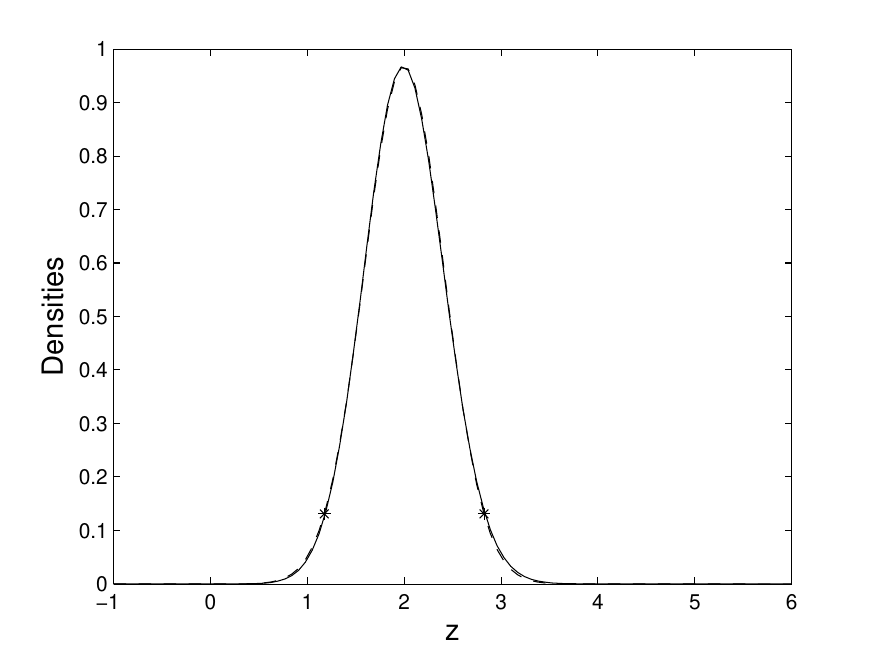} &
\includegraphics[width=0.46\textwidth]{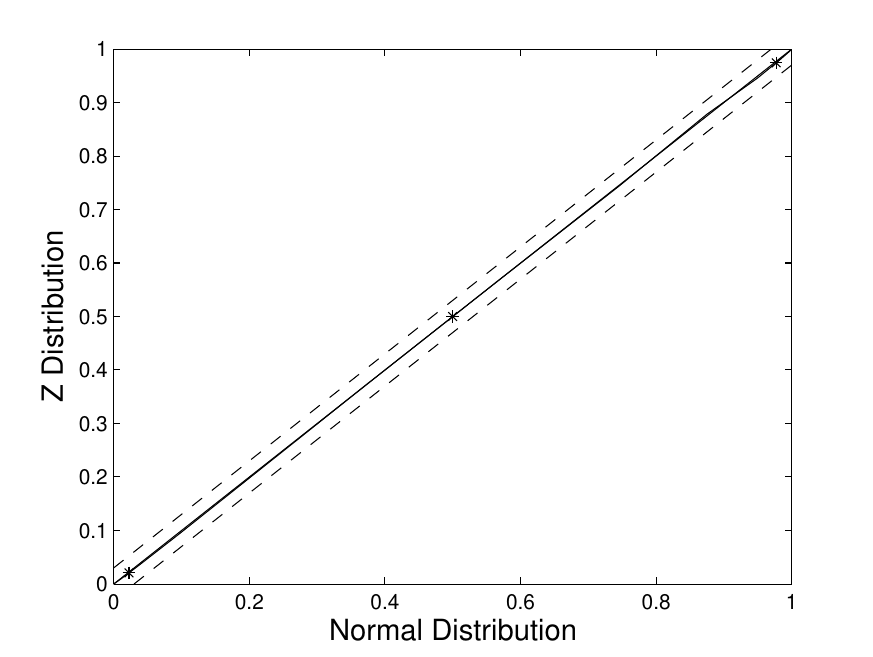} \\
(a) & (b)
\end{tabular}
\caption{Example 3. A case where the normal approximation (dashes) to $F_{Z}$ (solid line) is very good; (a) Density functions; (b) ROC curve (solid), $\pm 0.03$ band in dashes.}
\label{fig:ex3}
\end{figure}

\begin{figure}[ht]
\centering
\begin{tabular}{cc}
\includegraphics[width=0.46\textwidth]{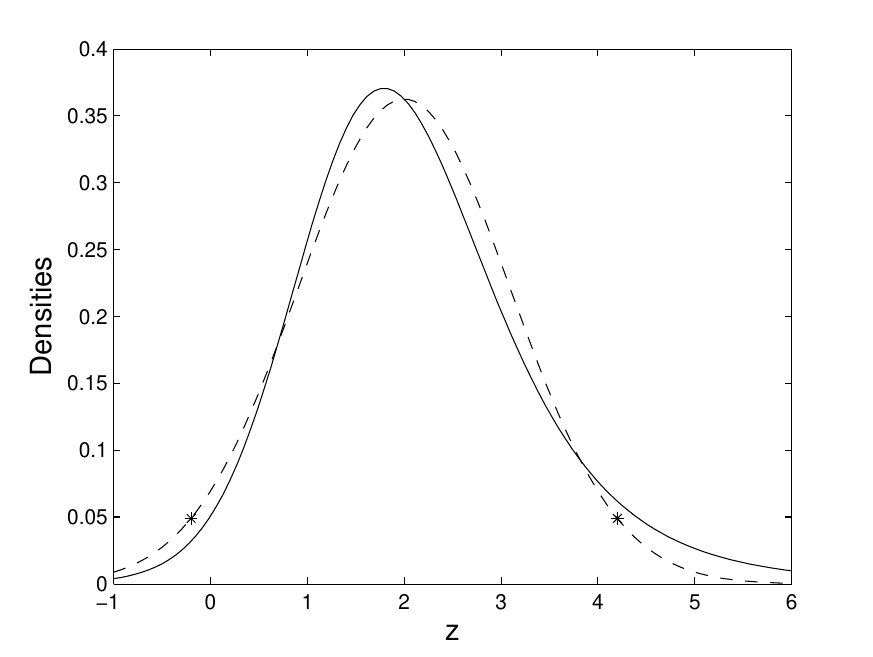} &
\includegraphics[width=0.46\textwidth]{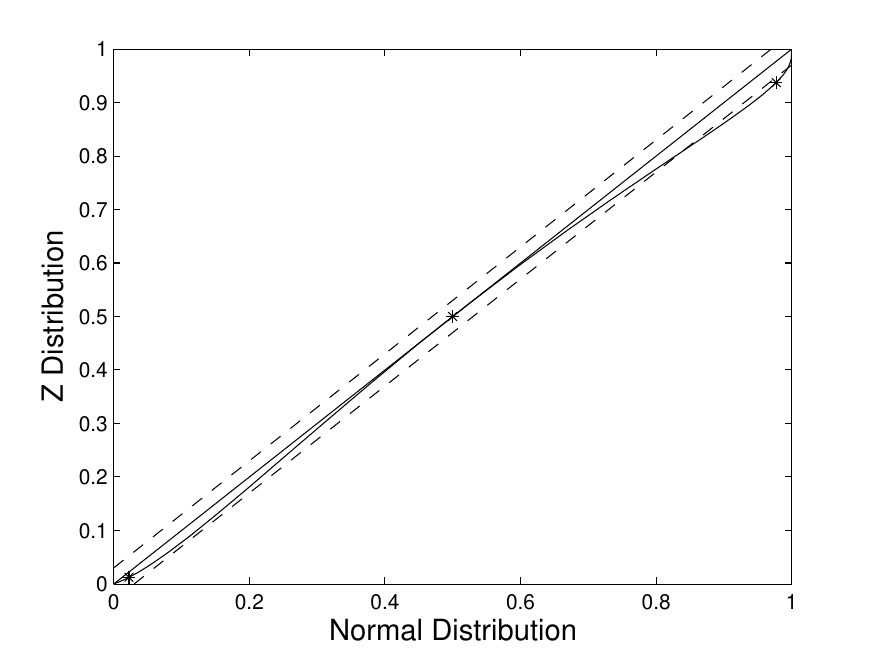} \\
(a) & (b)
\end{tabular}
\caption{Example 4. Case of a bad normal approximation to $F_{Z}$; (a) Density functions, $f_{Z}$ (solid line) and normal approximation (in dashes); (b) ROC curve (solid), $\pm 0.03$ band in dashes.}
\label{fig:ex4}
\end{figure}

\begin{figure}[ht]
\centering
\begin{tabular}{cc}
\includegraphics[width=0.46\textwidth]{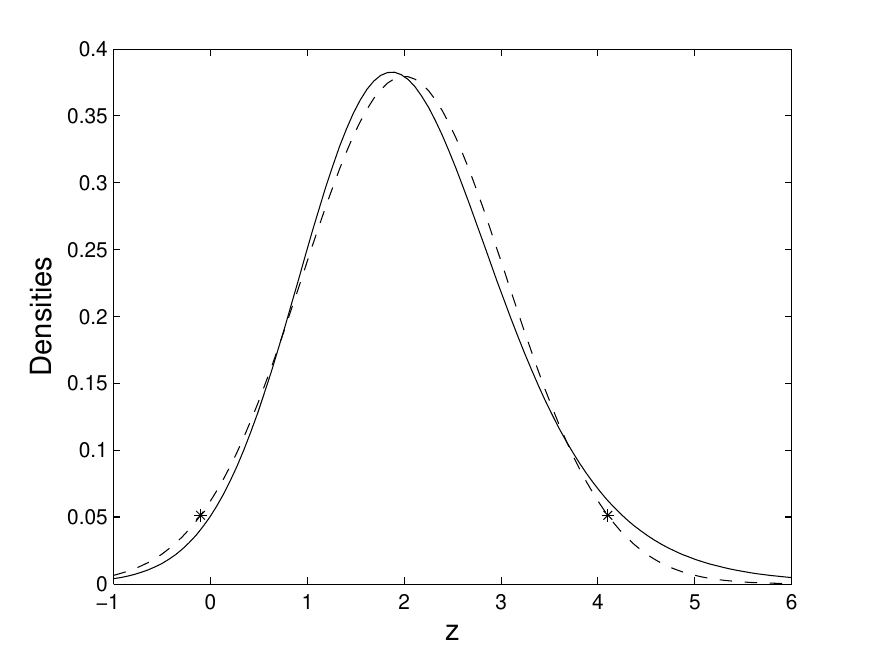} &
\includegraphics[width=0.46\textwidth]{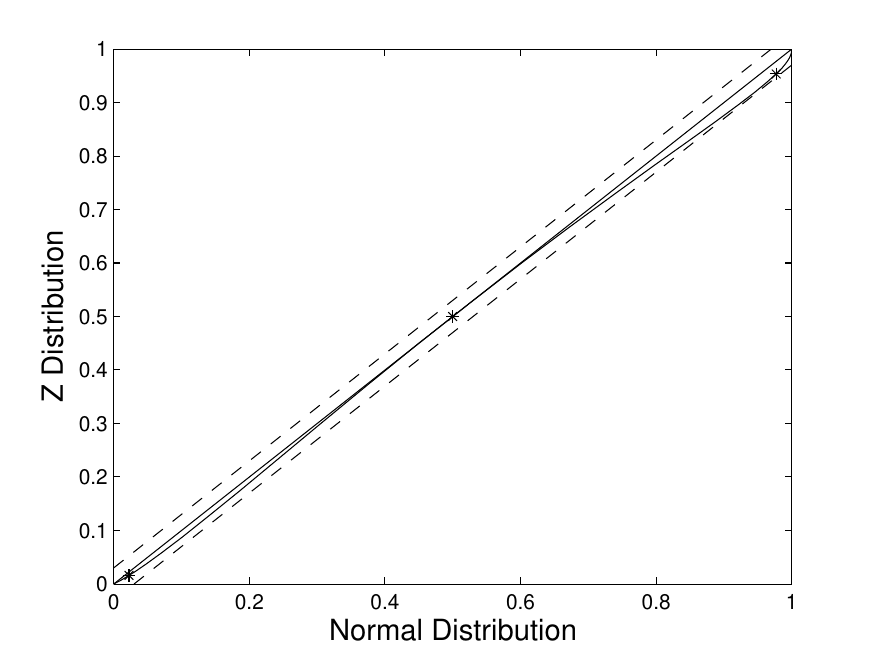} \\
(a) & (b)
\end{tabular}
\caption{Example 5. Case of a reasonable normal approximation to $F_{Z}$. (a) Density functions, $f_{Z}$ (solid line) and normal approximation (in dashes); (b) ROC curve (solid), $\pm 0.03$ band in dashes.}
\label{fig:ex5}
\end{figure}

In Table~\ref{tab:examples}, the corresponding values of $a=1/\delta _{x}$ and $b=1/\delta
_{y}$ are given as well; these are used in Marsaglia's empirical rule (\citeyear{M06};
see his Figure 4) for describing situations where it would not be possible
to find a reasonable normal approximation to $F_{Z}.$ Here, the first three
examples show for the same $\delta _{x}=0.2$, cases where the normal
approximation to $F_{Z}$ is bad, reasonable, and very good, according to the
corresponding value of $\delta _{y}$. Figure~\ref{fig:ex1} shows the plots of the
densities, the distributions, and the ROC curve of $F_{Z}$ and $G$ for
Example 1. Figures~\ref{fig:ex2} to~\ref{fig:ex5} show only, for brevity, the plots of densities and
the ROC curves for the remaining examples. A band of width $0.03 $ is marked
in dashes above and below the solid line $F_{Z}=G$ in the ROC\ curve plots.
The midpoint as well as the endpoints of interval $I$ are marked with
asterisks over the ROC curve. The endpoints of $I$ are also marked over the
normal approximation density on all plots.

Examples 2 and 3 contradict Marsaglia's empirical rule which would have
predicted that the normal approximation would not hold. In contrast it is
shown here that the proposed normal approximation is quite close to $F_{Z},$
within the interval $I.$ Note that for this $X$, any other $Y$ with $\delta
_{y}\leq 0.15$ also yields a good normal approximation $G$.

Example 4 shows a case where the approximation is bad even if Geary's rule
of thumb holds (that $\delta _{y}\leq 1/3$ for a good normal approximation);
see Figure~\ref{fig:ex4}. The associated $Y$ for such an $X$ would need to have $\delta
_{y}\leq 0.19$ for a reasonable normal approximation, as shown in Example 5
and Figure~\ref{fig:ex5}.

Overall, for $\varepsilon =0.03,$ the recommendation given in \cite{K00}
that $\delta _{y}<0.1$ for a good normal approximation seems to work well
for the values of $\delta _{x}$ that we explored. However for smaller values
of $\varepsilon $, a smaller upper bound for $\delta _{y}$ might be required.

\begin{table}[ht]
\centering
\caption{Examples of normal approximations to $F_{Z}$.}
\label{tab:examples}
\begin{tabular}{cccccc}
\toprule
Example & $\delta_{x}$ & $\delta_{y}$ & $a$ & $b$ & Normal approximation \\
\midrule
1 & 0.2 & 0.3 & 5 & 3.3 & Bad \\
2 & 0.2 & 0.15 & 5 & 6.7 & Reasonable \\
3 & 0.2 & 0.05 & 5 & 20 & Good \\
4 & 0.49 & 0.25 & 2.04 & 4 & Bad \\
5 & 0.49 & 0.19 & 2.04 & 5.26 & Reasonable \\
\bottomrule
\end{tabular}
\end{table}

\section{Practical Application}
\label{sec:application}

Paired independent normal observations consisting of flow cytometer
measurements of an experimental plant $\left( X\right) $ with unknown
nuclear DNA content and the corresponding control plant $\left( Y\right) ,$
with a well known nuclear DNA content, were taken for eight adult
experimental plants. The goal of the experiment was to estimate the nuclear
genome size of the experimental plant. More details are given in \cite{DS01}
where proper statistical models are discussed to obtain inferences about the
common ratio $\beta $ of the normal means for all pairs. The ratio $\beta $
is proportional to the DNA nuclear content of the plant of interest. Those
methods were applied to the present data set and other observations to
estimate successfully the DNA content of this experimental plant as part of
the project \textquotedblleft Programa General de Apoyo y Desarrollo Tecnol\'{o}gico a la Cadena Productiva Agave-Tequila\textquotedblright\ sponsored
by the Mexican Government and the Consejo Regulador del Tequila, where CIMAT
participated providing statistical consulting.

Here the mentioned paired data set, given below in Table~\ref{tab:plants}, will be used to
exemplify a case where the proposed normal approximation of Section~\ref{sec:approx} is
practically indistinguishable from the distribution $F_{Z}$ within an
interval $I$ that is also given explicitly below. The maximum likelihood
estimates of the parameters obtained from the pairs $\left(
x_{i},y_{i}\right) ,$ $i=1,...,8,$ will be used to calculate the proposed
normal approximation and $f_Z$ in order to show their proximity. These are:
$\hat{\mu}_{x}=77.125,$\ $\hat{\mu}_{y}=50.154,$\ $\hat{\sigma}_{x}=2.104,$\
$\hat{\sigma}_{y}=1.040,$ $\hat{\beta}=1.5378,\ \hat{\rho}=0.496,$ $\hat{\delta}_{x}=0.0273$ , $\hat{\delta}_{y}=0.0208,$ $\hat{\sigma}_{z}=0.0528.$

\begin{table}[ht]
\centering
\caption{Paired data for eight adult plants.}
\label{tab:plants}
\begin{tabular}{ccc}
\toprule
Pair & Experimental plant & Control plant \\
\midrule
1 & 80.773 & 51.668 \\
2 & 78.293 & 49.928 \\
3 & 75.424 & 49.768 \\
4 & 74.535 & 48.214 \\
5 & 79.052 & 51.033 \\
6 & 75.106 & 49.478 \\
7 & 78.188 & 51.240 \\
8 & 75.632 & 49.904 \\
\bottomrule
\end{tabular}
\end{table}

For example for the value $\lambda =0.35$ (which is smaller than one as
required in Theorem~\ref{thm:approx}) and for the mentioned estimates, the
interval $I$ of \eqref{intervalo} is $I=\left[ 1.387,1.688\right] .$ As an example, for a value of $\varepsilon =0.0038,$ there is an
associated value of $\gamma \left( \varepsilon \right) =0.02094$ (obtained
by trial and error), such that if $\delta _{y}\leq \gamma \left( \varepsilon
\right) ,$ as in \eqref{desigdelta}, then the inequality \eqref{desigdist} of Theorem~\ref{thm:approx} holds for any $z$
within $I.$ Since the estimate $\hat{\delta}_{y}$ is smaller than this value
of $\gamma \left( \varepsilon \right) ,$ consequently it will fulfill the
inequality \eqref{desigdist} of Theorem~\ref{thm:approx}
within this interval.

Note that the estimated value $\hat{\delta}_{y}$ is fixed, so that given the
selected $\lambda =0.35$ there is a smallest value of $\varepsilon $ for
which Theorem~\ref{thm:approx} holds for the associated interval $I$. This
value is precisely $\varepsilon =0.0038.$ Theorem~\ref{thm:approx} certainly
holds for any other value of $\varepsilon ,$ smaller than this value, but
then another random variable $Y$ different from the one considered here,
with a smaller $\delta _{y}$ would be the one that would fulfill Theorem~\ref{thm:approx}.

\begin{figure}[ht]
\centering
\begin{tabular}{cc}
\includegraphics[width=0.46\textwidth]{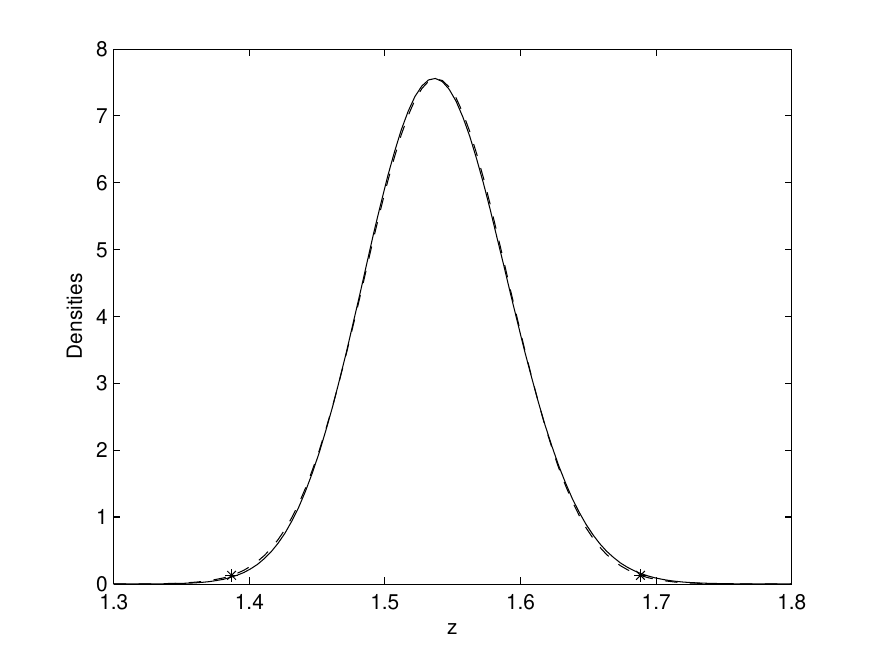} &
\includegraphics[width=0.46\textwidth]{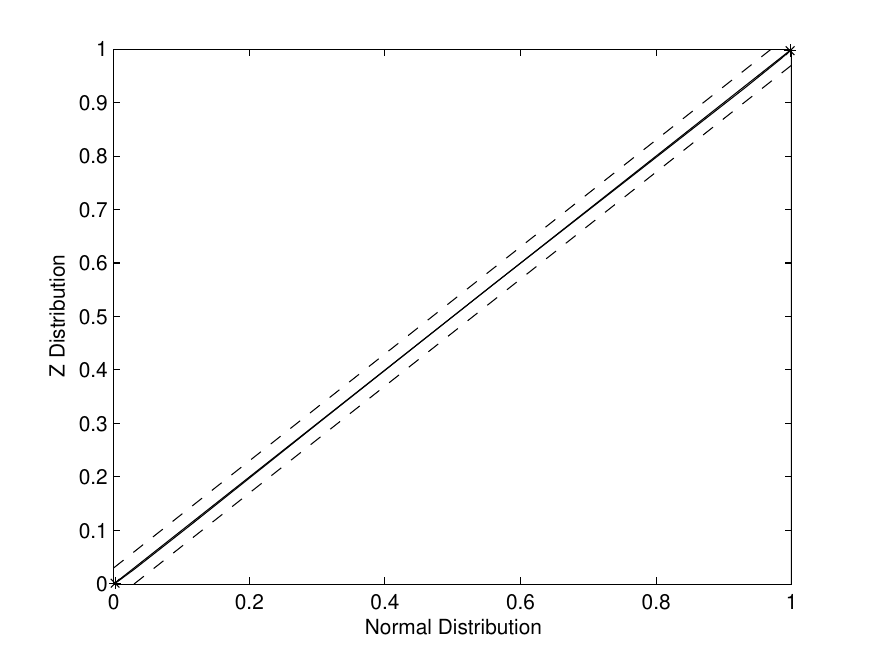} \\
(a) & (b)
\end{tabular}
\caption{Paired data of adult experimental plants: (a) Estimated normal approximation of Section~\ref{sec:approx} (in dashes) and $f_{Z}$ (solid line); (b) Corresponding ROC curve (solid line), $\pm 0.03$ band (in dashes).}
\label{fig:plants}
\end{figure}

Figure~\ref{fig:plants}a shows the densities of the above mentioned normal approximation
and $f_{Z};$ the interval $I$ is marked with asterisks over these curves
that almost overlap everywhere, indicating that the normal approximation is
very close to $f_{Z}.$ Figure~\ref{fig:plants}b shows the corresponding ROC curve which
practically overlaps the 45 degree line, indicating the closeness of these
distributions. A band of an arbitrary width $0.03$ is marked in dashes,
above and below the diagonal line. Verifying the closeness of a normal
distribution to $F_{Z}$ is not made in cytometry to our knowledge, even when
a normal distribution is frequently used to simplify inferences about $\beta
$.

\section{Conclusions}
\label{sec:conclusions}

It has been proven here that for any normal random variable $X$ with
positive mean and coefficient of variation $\delta _{x}\leq 1$, there exists
another independent normal variable $Y$ with positive mean and a small
coefficient of variation, fulfilling some conditions, such that their ratio $Z$ can be well approximated within a given interval with the proposed normal
distribution provided in Section~\ref{sec:approx}. Once any such $Y$ has this property, any
other $Y^{\ast }$ with a smaller coefficient of variation will satisfy this
result as well.

It was also shown here how the ROC curves are useful to check the proximity
or discrepancy between the proposed normal approximation and the
distribution of $Z,$ for any given pair of independent normal random
variables $X$, $Y$ with positive means.

\section*{Acknowledgments}
The authors would like to thank the referee and the
editor for their insightful comments, as well as Dr. David A. Sprott for
fruitful discussions. The authors also thank the Consejo Regulador del
Tequila for facilitating the data set of Section~\ref{sec:application}. Finally, the second
author thanks CIMAT for the support that was given while working on this
manuscript.

\section*{Appendix}

For the proof of Theorem~\ref{thm:approx}, the parametrization $\left( \beta
,\rho ,\delta _{y}\right) $ will be used first for the sake of simpler
algebraic expressions. However, the alternative parametrization $\left(
\beta ,\delta _{x},\delta _{y}\right) $ will be used when taking limits when
$\delta _{y}$ tends to zero.

Consider the arguments of the functions $F^{\ast }$ given in \eqref{HinkleyAprox} and of the proposed normal approximation $G$ given in \eqref{noraprox} for $z>0,$ and define them as
\begin{equation*}
h_{1}\left( z\right) =\frac{z-\beta }{\delta _{y}\sqrt{\rho ^{-2}+z^{2}}},\
\text{and\ }\ h_{2}\left( z\right) =\frac{z-\beta }{\delta _{y}\sqrt{\rho
^{-2}+\beta ^{2}}},
\end{equation*}
respectively. That is, $G\left( z\right) =\Phi \left[ h_{2}\left(
z\right) \right] ,$ and$\,\,F^{\ast }\left( z\right) =\Phi \left[
h_{1}\left( z\right) \right] .$ Also, define the difference between these
two functions as
\begin{equation*}
w\left( z\right) =h_{2}\left( z\right) -h_{1}\left( z\right) =\frac{\left(
z-\beta \right) }{\delta _{y}}\left( \frac{1}{\sqrt{\rho ^{-2}+\beta ^{2}}}-\frac{1}{\sqrt{\rho ^{-2}+z^{2}}}\right) .
\end{equation*}

Notice again that $h_{1}$ and $h_{2}$ differ only in a term within the
square root of their denominator$.$

The outline of the proof is as follows. First, it will be proved that for
all $z\in I,\ \ h_{2}\left( z\right) \geq h_{1}\left( z\right) ,$ or
equivalently that $w\left( z\right) \geq 0.$

Second, it will be proved that $w\left( z\right) $ is decreasing in $[\beta
-\sigma _{z}/\lambda ,\beta )$ and increasing in $[\beta ,\beta +\sigma
_{z}/\lambda ].$ For that purpose its first derivative will be proved to be
negative in the former interval, while positive in the latter interval. This
will imply then that $w\left( z\right) $ achieves its maximum, precisely at
one of the endpoints of the interval $I,$ since it takes a minimum and a
value of zero at its midpoint where $w\left( \beta \right) =0.$ Since the
right endpoint of $I$ has a larger value of $w\left( z\right) $ than the
left endpoint, therefore the largest difference between $h_{1}$ and $h_{2}$
in the interval $I$ is achieved precisely at the right endpoint.

Third it will be proved that this maximum difference can be made as small as
desired by making $\delta _{y}$ sufficiently small. By doing this, a bound
for the difference between $G\left( z\right) $ and $F^{\ast }\left( z\right)
$ is found for all $z$ in the interval $I$. Since \cite{H69} proved that $F_{Z}$ converges uniformly to $F^{\ast }\left( z\right) $ as well, then
another upper bound exists for the difference between these two functions
that can be made as small as desired by controlling $\delta _{y}.$

Finally, applying the triangle inequality to the differences between the
three functions of interest, $G\left( z\right) ,$ $F^{\ast }\left( z\right) $
and $F_{Z}\left( z\right) $, it is proved that the difference between the
proposed normal approximation $G$ and $F_{Z}$ can be made as small as
desired.

\bigskip

\textbf{Proof:}

As mentioned, it will be proved first that for all $z\in I,\ \ h_{2}\left(
z\right) \geq h_{1}\left( z\right) ,$ or equivalently that $w\left( z\right)
\geq 0.$ This holds because for $z\ $in $[\beta -\sigma _{z}/\lambda ,\beta
),$ the fact that $z<\beta $ implies that
\begin{equation}
\label{equ1}
\frac{1}{\sqrt{\rho ^{-2}+\beta ^{2}}}\leq \frac{1}{\sqrt{\rho ^{-2}+z^{2}}}.
\end{equation}

Since $\left( z-\beta \right) $ is negative in this interval, multiplying
both sides of the above inequality yields that $h_{2}\left( z\right) \geq
h_{1}\left( z\right) .$ Now, for $z$ in $[\beta ,\beta +\sigma _{z}/\lambda
],$ the reverse inequality holds for \eqref{equ1}, and since
the term $\left( z-\beta \right) $ is positive, after multiplying both sides
of the inequality, one obtains again $h_{2}\left( z\right) \geq h_{1}\left(
z\right) $. Therefore, for all $z\in I,$ $w\left( z\right) \geq 0;$ the
equality is achieved at $\beta .$

For the second part of the proof, note that the derivative of $w\left(
z\right) $ is
\begin{equation*}
\frac{d\ w\left( z\right) }{dz}=\frac{dh_{2}\left( z\right) }{dz}-\frac{dh_{1}\left( z\right) }{dz}=\frac{1}{\delta _{y}}\left[ \frac{1}{\sqrt{\rho
^{-2}+\beta ^{2}}}-\frac{\rho ^{-2}+z\beta }{\left( \rho ^{-2}+z^{2}\right)
^{3/2}}\right] .
\end{equation*}

For $z\ $in $[\beta -\sigma _{z}/\lambda ,\beta ),$ since $z<\beta ,$
\begin{align*}
\frac{d\ w\left( z\right) }{dz}&<\frac{1}{\delta _{y}}\left[ \frac{1}{\sqrt{\rho ^{-2}+\beta ^{2}}}-\frac{\rho ^{-2}+z^{2}}{\left( \rho
^{-2}+z^{2}\right) ^{3/2}}\right] \\
&=\frac{1}{\delta _{y}}\left[ \frac{1}{\sqrt{\rho ^{-2}+\beta ^{2}}}-\frac{1}{\sqrt{\rho ^{-2}+z^{2}}}\right] <0.
\end{align*}

For $z\ $in $(\beta ,\beta +\sigma _{z}/\lambda ],$ since $z>\beta ,$
\begin{align*}
\frac{d\ w\left( z\right) }{dz}&>\frac{1}{\delta _{y}}\left[ \frac{1}{\sqrt{\rho ^{-2}+\beta ^{2}}}-\frac{\rho ^{-2}+z\beta }{\left( \rho ^{-2}+z\beta
\right) ^{3/2}}\right] \\
&=\frac{1}{\delta _{y}}\left[ \frac{1}{\sqrt{\rho ^{-2}+\beta ^{2}}}-\frac{1}{\sqrt{\rho ^{-2}+z\beta }}\right] >0.
\end{align*}

Therefore $w\left( z\right) $ is decreasing in $[\beta -\sigma _{z}/\lambda
,\beta ),$ since it has a negative derivative in this interval, and
increasing in $(\beta ,\beta +\sigma _{z}/\lambda ]$ because of having a
positive derivative here. By simplifying the following inequality, it is
straightforward to prove that
\begin{equation*}
w\left( \beta -\sigma _{z}/\lambda \right) \leq w\left( \beta +\sigma
_{z}/\lambda \right) .
\end{equation*}

Therefore, $w\left( z\right) $ reaches a maximum at the right endpoint of
the interval $I,$ at $z=\beta +\sigma _{z}/\lambda .$

For the third part of the proof, this maximum difference at the right
endpoint is the largest. For convenience, it will be expressed now as a
function of the parameters $\left( \beta ,\delta _{x},\delta _{y}\right) $,
\begin{equation*}
w\left( \beta +\sigma _{z}/\lambda \right) =A\left( \delta _{y},\delta
_{x}\right) =\frac{1}{\lambda }-\frac{1}{\lambda }\frac{\sqrt{\delta
_{x}^{2}+\delta _{y}^{2}}}{\sqrt{\delta _{x}^{2}+\delta _{y}^{2}\left( 1+\frac{1}{\lambda }\sqrt{\delta _{x}^{2}+\delta _{y}^{2}}\right) ^{2}}}.
\end{equation*}

Note that this quantity approaches zero when $\delta _{y}$ tends to zero;
that is,
\begin{equation*}
\lim_{\delta _{y}\rightarrow 0}A\left( \delta _{y},\delta _{x}\right) =0.
\end{equation*}

The definition of this limit implies that for every $\varepsilon _{1}>0,$
there exists a value $\eta \left( \varepsilon _{1}\right) >0$ such that if $\delta _{y}<\eta \left( \varepsilon _{1}\right) ,$ then
\begin{equation*}
w\left( \beta +\sigma _{z}/\lambda \right) =A\left( \delta _{y},\delta
_{x}\right) <\varepsilon _{1}.
\end{equation*}

Therefore the following holds for such $\delta _{y}$ and $z\in I$,
\begin{equation}
\label{epsi1}
0\leq h_{2}\left( z\right) -h_{1}\left( z\right) \leq w\left( \beta +\sigma
_{z}/\lambda \right) <\varepsilon _{1}.
\end{equation}

Then for $z\in I,$ note that $\Phi \left[ h_{2}\left( z\right) \right] \geq
\Phi \left[ h_{1}\left( z\right) \right] $ since the standard normal
distribution is an increasing function and $h_{2}\left( z\right) \geq
h_{1}\left( z\right) .$ Also, for the same reason, expression \eqref{epsi1} implies that $\Phi \left[ h_{1}\left( z\right) \right]
>\Phi \left[ h_{2}\left( z\right) -\varepsilon _{1}\right] .$ Then,
\begin{align}
\label{difihink}
\left\vert G\left( z\right) -F^{\ast }\left( z\right) \right\vert &=\Phi
\left[ h_{2}\left( z\right) \right] -\Phi \left[ h_{1}\left( z\right) \right]
<\Phi \left[ h_{2}\left( z\right) \right] -\Phi \left[ h_{2}\left( z\right)
-\varepsilon _{1}\right]  \notag \\
&=\int_{h_{2}\left( z\right) -\varepsilon _{1}}^{h_{2}\left( z\right) }\phi
\left( t\right) dt\overset{(\ast )}{=}\phi \left( t_{0}\right) \varepsilon
_{1}\leq \frac{\varepsilon _{1}}{\sqrt{2\pi }}.
\end{align}

The last equality $\left( \ast \right) $ in \eqref{difihink}
is obtained after applying the integral mean value theorem to this
expression, where $\phi \left( t\right) $ is the standard normal density;
the value $t_{0}$ is the point in the interval $(h_{2}\left( z\right)
-\varepsilon _{1},h_{2}\left( z\right) )$ for which the mean value theorem
holds. The last inequality holds because the maximum of $\phi \left(
t\right) $ is $1/\sqrt{2\pi }.$ Note that we have obtained in this way an
upper bound for the difference between the proposed normal approximation $G\left( z\right) $ and Hinkley's approximation $F^{\ast }\left( z\right) $
that can be made as small as desired by making $\delta _{y}$ sufficiently
small. That is,
\begin{equation}
\label{normalhinkley}
\left\vert G\left( z\right) -F^{\ast }\left( z\right) \right\vert <\frac{\varepsilon _{1}}{\sqrt{2\pi }}.
\end{equation}

\cite{H69} proved that $F_{Z}$ converges uniformly to $F^{\ast }$ when $\delta _{y}\rightarrow 0$. Therefore, for every $\varepsilon _{2}>0,$ there
exists $\nu \left( \varepsilon _{2}\right) $ such that if $\delta _{y}<\nu
\left( \varepsilon _{2}\right) $, then
\begin{equation}
\label{hinkleyespilon}
\left\vert F^{\ast }\left( z\right) -F_{Z}\left( z\right) \right\vert
<\varepsilon _{2}.
\end{equation}

For the final part of the proof note that for every $\varepsilon >0$, if $0<\delta _{y}<\gamma =\min \left\{ \eta \left( \varepsilon _{1}\right) ,\nu
\left( \varepsilon _{2}\right) ,\sqrt{\lambda ^{2}-\delta _{x}^{2}}\right\} $
and $z\in I$, then by the triangle inequality,
\begin{equation*}
\left\vert G\left( z\right) -F_{Z}\left( z\right) \right\vert \leq
\left\vert G\left( z\right) -F^{\ast }\left( z\right) \right\vert
+\left\vert F^{\ast }\left( z\right) -F_{Z}\left( z\right) \right\vert \leq
\frac{\varepsilon _{1}}{\sqrt{2\pi }}+\varepsilon _{2}=\varepsilon ,
\end{equation*}
for suitable selections of $\varepsilon _{1}$ and $\varepsilon
_{2} $ that satisfy that $\varepsilon =(\varepsilon _{1}/\sqrt{2\pi }+\varepsilon _{2}).$

So finally, for every $\varepsilon >0,$ the proposed normal approximation $G\left( z\right) $ can be as close as desired to $F_{Z}\left( z\right) $ in
the interval $I,$ for a sufficiently small value of $\delta _{y}.$ Therefore
the proof is complete.

\end{document}